\documentclass[12pt]{article}
\usepackage[a4paper, margin=1.5cm]{geometry}

\usepackage[english]{babel}

\usepackage{amssymb,amsmath,amsthm}
\usepackage{mathtools}
\usepackage{cite}
\usepackage{enumitem}
\usepackage{multirow}
\usepackage{diagbox}
\usepackage{tikz}
\usepackage{subfig}

\theoremstyle{plain}
\newtheorem{theorem}{Theorem}[section]
\newtheorem{lemma}[theorem]{Lemma}
\newtheorem{proposition}[theorem]{Proposition}

\theoremstyle{definition}
\newtheorem{definition}[theorem]{Definition}
\newtheorem{problem}[theorem]{Problem}
\newtheorem{example}[theorem]{Example}

\newcommand{\arxiv}[2]{\href{https://arxiv.org/abs/#1}{\texttt{arXiv:#1}} \texttt{[#2]}}
\newcommand{\doi}[1]{\url{https://doi.org/#1}}

\let\le=\leqslant
\let\ge=\geqslant

\DeclareMathOperator{\Var}{Var}
\newcommand{\Sol}{L}

\usepackage{authblk}

\usepackage[colorlinks=true,citecolor=black,linkcolor=black,urlcolor=blue]{hyperref}

\def\dj{d\kern-0.4em\char"16\kern-0.1em}

\title{Counting arithmetic expressions in\\$n$ distinct variables up to relabeling}

\author[1]{Ivan Stošić\thanks{Email address: \texttt{ivan100sic@gmail.com}.}}
\author[2,3,4]{Ivan Damnjanović\thanks{Corresponding author. Email address: \texttt{ivan.damnjanovic@turing.mi.sanu.ac.rs}.}}

\affil[1]{Faculty of Sciences and Mathematics, University of Niš, Niš, Serbia}
\affil[2]{Mathematical Institute of the Serbian Academy of Sciences and Arts, Belgrade, Serbia}
\affil[3]{Faculty of Electronic Engineering, University of Niš, Niš, Serbia}
\affil[4]{FAMNIT, University of Primorska, Koper, Slovenia}

\date{}

\begin{document}

\maketitle

\begin{abstract}
An expression tree is an ordered rooted tree in which each internal node is associated with an operation, and each leaf is labeled by a formal variable from a countably infinite set $X$.
For any field $\mathbb{F}$, an arithmetic expression can then be represented by such a tree and regarded as an element of the field of fractions $\mathbb{F}(X)$ obtained by evaluating the operations encoded by the tree.
Recently, a $\Theta(n^2)$ algorithm was derived for counting arithmetic expressions in $n$ given distinct variables, with various restrictions on the allowed arithmetic operations.
Here, we derive a $\Theta(n^2)$ algorithm based on the Euler transform that completely resolves the natural related problem of counting arithmetic expressions in $n$ distinct variables up to relabeling, where two expressions are considered equivalent if one can be obtained from the other by applying a bijection between their respective sets of variables.
\end{abstract}



\section{Introduction}

An \emph{expression tree} is an ordered rooted tree whose internal nodes represent operations to be performed, while its leaves are labeled by formal variables \cite{Gopal2010, Preiss2000}. By an arithmetic expression, we mean the result of evaluating an expression tree whose operations are addition, additive inversion, subtraction, multiplication, multiplicative inversion and division. Here, we are only interested in the arithmetic expressions in distinct variables, i.e., those that can be obtained from an expression tree whose leaves are labeled by mutually distinct variables. Du \cite{Du2008} posed the problem of finding the number of arithmetic expressions in $n$ given distinct variables that can be constructed by using only the four standard binary arithmetic operations, while Radcliffe \cite{Radcliffe2012} posed the analogous problem where additive inversion is also allowed. In both problems, two expressions such as $x_1 + x_2$ and $x_2 + x_1$ are the same arithmetic expression, as are $x_1 \times (x_2 \div x_3)$ and $x_2 \div (x_3 \div x_1)$.

Throughout the paper, we assume that the variables are chosen from a countably infinite set~$X$. Following \cite{StoRanDam2026}, for any field $\mathbb{F}$, we define an \emph{$\mathbb{F}$-arithmetic expression} as an element of the field of fractions $\mathbb{F}(X)$ that can be obtained by evaluating an expression tree whose leaves are labeled by mutually distinct variables from~$X$. The problem of Radcliffe was solved for $\mathbb{R}$-arithmetic expressions in \cite{StoDamRan2025} through a $\Theta(n^2)$ algorithm. This solution was then extended in \cite{StoRanDam2026} to $\mathbb{F}$-arithmetic expressions over an arbitrary field $\mathbb{F}$ and to several variants of the problem where only certain operations are allowed. More precisely, the following two groups of restrictions were considered.

\begin{enumerate}[label=\textbf{(\roman*)}]

\item The operations involving addition were restricted to one of NA (no addition), OA (only addition), AS (addition and subtraction) and AI (addition, subtraction and additive inversion).

\item The operations involving multiplication were restricted to one of NM (no multiplication), OM (only multiplication), MD (multiplication and division) and MI (multiplication, division and multiplicative inversion).

\end{enumerate}

By combining the two groups of restrictions, we obtain 16 counting problems in total. In particular, the problems of Du and Radcliffe correspond to the restrictions (AS, MD) and (AI, MD), respectively. Among these 16 counting problems, seven are trivial, while the remaining nine were all solved in \cite{StoRanDam2026} through a $\Theta(n^2)$ algorithm. The strategy relied on the notions of sum-type and product-type expressions, whose structural decomposition properties were investigated through formal partial derivatives. The obtained results were then used to solve these nine problems through recurrence relations suitable for dynamic programming.

In all the counting problems from \cite{StoRanDam2026}, including the problems of Du and Radcliffe, the variables are distinguishable. For example, the expressions $x_1 + x_2 - x_3$, $x_1 - x_2 + x_3$ and $x_2 + x_3 - x_1$ are three of the 68 $\mathbb{R}$-arithmetic expressions in the three distinct variables $x_1, x_2, x_3$ that can be constructed by using the four standard binary arithmetic operations. Since each of these three expressions can be obtained from any other by renaming the variables, it is natural to regard them as equivalent up to relabeling.

\begin{table}[t]
\centering
\renewcommand{\arraystretch}{1.6}
\begin{tabular}{|l|c|c|c|c|}
\hline
\multirow{2}{*}[-1.5pt]{Form} & \multicolumn{2}{c|}{With additive inversion} & \multicolumn{2}{c|}{Without additive inversion} \\
\cline{2-5}
& Expressions & Up to relabeling & Expressions & Up to relabeling \\
\hline
\hline
$\pm x_1 \pm x_2 \pm x_3$ & 8 & 4 & 7 & 3 \\
\hline
$\pm x_i x_j \pm x_k$ & 12 & 4 & 9 & 3 \\
\hline
\rule[-12.7pt]{0pt}{33.2pt}\raisebox{3pt}{$\pm \dfrac{x_i}{x_j} \pm x_k$} & 24 & 4 & 18 & 3 \\
\hline
$\pm x_1 x_2 x_3$ & 2 & 2 & 1 & 1 \\
\hline
\rule[-12.7pt]{0pt}{33.2pt}\raisebox{2.2pt}{$\pm \dfrac{x_i x_j}{x_k}$} & 6 & 2 & 3 & 1 \\
\hline
\rule[-12.7pt]{0pt}{33.2pt}\raisebox{3pt}{$\pm \dfrac{x_i}{x_j x_k}$} & 6 & 2 & 3 & 1 \\
\hline
$(\pm x_i \pm x_j) x_k$ & 12 & 3 & 9 & 2 \\
\hline
\rule[-12.7pt]{0pt}{33.2pt}\raisebox{0.8pt}{$\dfrac{\pm x_i \pm x_j}{x_k}$} & 12 & 3 & 9 & 2 \\
\hline
\rule[-12.7pt]{0pt}{33.2pt}\raisebox{3pt}{$\dfrac{x_k}{\pm x_i \pm x_j}$} & 12 & 3 & 9 & 2 \\
\hline
\hline
Total & 94 & 27 & 68 & 18 \\
\hline
\end{tabular}
\caption{The number of $\mathbb{R}$-arithmetic expressions in the three distinct variables $x_1, x_2, x_3$ that can be constructed by using the four standard binary arithmetic operations, with and without additive inversion, together with the number of such expressions up to relabeling. Here, $i, j, k$ denote mutually distinct indices from $\{1, 2, 3\}$.}
\label{tab_three}
\end{table}

Equivalence up to relabeling can be formalized as follows. For any field $\mathbb{F}$, each permutation $\varphi$ of $X$ gives rise to a unique automorphism of $\mathbb{F}(X)$ that fixes $\mathbb{F}$ elementwise and maps $x$ to $\varphi(x)$ for every $x \in X$, where $x$ and $\varphi(x)$ are regarded as elements of $\mathbb{F}(X)$. We say that two $\mathbb{F}$-arithmetic expressions $f$ and $g$ are \emph{equivalent up to relabeling} if $g$ is the image of $f$ under such an automorphism. Clearly, equivalence up to relabeling is an equivalence relation. Table \ref{tab_three} shows that the 68 $\mathbb{R}$-arithmetic expressions from the problem of Du for three distinct variables form 18 equivalence classes, while the 94 $\mathbb{R}$-arithmetic expressions from the problem of Radcliffe for three distinct variables form 27 equivalence classes.

Arithmetic expressions up to relabeling have already been counted in some special cases. For any field $\mathbb{F}$, the $\mathbb{F}$-arithmetic expressions under the restrictions (OA, OM) correspond to the two-terminal series--parallel networks, with the variables corresponding to the edges. Thus, counting these expressions up to relabeling amounts to counting the series--parallel networks with unlabeled edges. This problem was first investigated by MacMahon \cite{MacMahon1994} in 1892 and later by Riordan and Shannon \cite{RiShan1942}, while further enumerative results on series--parallel networks were obtained by Moon \cite{Moon1987}.

Recently, Cohen \cite{Cohen2026} considered the arithmetic expressions over the projectively extended real line in $n$ distinct variables that can be constructed by using the four standard binary arithmetic operations, and derived recurrence relations for the number of such expressions up to relabeling. Here, we consider the following more general problem, which encompasses arbitrary fields and the 16 combinations of restrictions described above.

\begin{problem}\label{main_problem}
Let $\mathbb{F}$ be any field, let $n \in \mathbb{N}$, let $\alpha \in \{\mathrm{NA}, \mathrm{OA}, \mathrm{AS}, \mathrm{AI}\}$ and let $\beta \in \{\mathrm{NM}, \mathrm{OM}, \mathrm{MD}, \linebreak \mathrm{MI}\}$. Find the number of $\mathbb{F}$-arithmetic expressions in $n$ distinct variables that can be obtained from an expression tree under the restrictions $\alpha$ and $\beta$, counted up to relabeling.
\end{problem}

Seven of the 16 counting problems from Problem \ref{main_problem} are trivial, and their solutions are given in Table \ref{tab_trivial}. In this paper, we fully solve the remaining nine counting problems, which completely resolves Problem \ref{main_problem}. Our solution provides a rigorous mathematical foundation for counting arithmetic expressions up to relabeling and extends the earlier work on this topic to arbitrary fields and to various combinations of restrictions imposed on the operations. The solution builds on the theory developed in \cite{StoRanDam2026} and relies on recurrence relations for the numbers of equivalence classes of sum-type and product-type expressions. Together with the Euler transform of integer sequences \cite{BerSlo1995}, these recurrence relations lead to an algorithm that uses $\Theta(n^2)$ arbitrary precision arithmetic operations and $\Theta(n)$ memory, measured in the number of stored arbitrary precision integers. Additionally, we provide an efficient \texttt{C++} implementation of the algorithm.

\begin{table}[t]
\centering
\renewcommand{\arraystretch}{1.6}
\begin{tabular}{|c||c|c|c|c|}
\hline
\diagbox{$\alpha$}{$\beta$} & NM & OM & MD & MI \\
\hline
\hline
NA & \rule[-19pt]{0pt}{44pt}$\begin{cases} 0, & n \ge 2,\\ 1, & n = 1 \end{cases}$ & $1$ & $n$ & $n+1$ \\
\hline
OA & $1$ & $\star$ & $\star$ & $\star$ \\
\hline
AS & \rule[-19pt]{0pt}{44pt}$\begin{cases} n, & \operatorname{char}(\mathbb{F}) \neq 2,\\ 1, & \operatorname{char}(\mathbb{F}) = 2 \end{cases}$ & $\star$ & $\star$ & $\star$ \\
\hline
AI & \rule[-19pt]{0pt}{44pt}$\begin{cases} n+1, & \operatorname{char}(\mathbb{F}) \neq 2,\\ 1, & \operatorname{char}(\mathbb{F}) = 2 \end{cases}$ & $\star$ & $\star$ & $\star$ \\
\hline
\end{tabular}
\caption{The number of $\mathbb{F}$-arithmetic expressions in $n$ distinct variables that can be obtained from an expression tree under the restrictions $\alpha$ and $\beta$, counted up to relabeling. The solution for each of the seven trivial counting problems is explicitly given, while the remaining nine are marked by $\star$.}
\label{tab_trivial}
\end{table}

The rest of the paper is organized as follows. In Section \ref{sc_preliminaries}, we introduce the necessary notation and present the previously known results from~\cite{StoRanDam2026} that our approach builds on. Afterwards, in Section \ref{sc_main}, we derive all the new structural results concerning equivalence up to relabeling, including a characterization of the $\mathbb{F}$-arithmetic expressions that are equivalent up to relabeling to their own additive inverse. These results are then used in Section \ref{sc_recurrences} to derive recurrence relations for the numbers of equivalence classes of sum-type and product-type expressions up to relabeling. Afterwards, in Section \ref{sc_algorithm}, we turn these recurrence relations into the desired algorithm based on the Euler transform and dynamic programming. We conclude the paper in Section \ref{sc_conclusion} with a brief summary of our results and computations. The \texttt{C++} implementation of the derived algorithm is available in \cite{GitLab}.

\section{Preliminaries}\label{sc_preliminaries}

For any field $\mathbb{F}$, let $\mathbb{F}[X]$ denote the ring of polynomials in the variables from $X$ with coefficients from $\mathbb{F}$, and let $\mathbb{F}(X)$ denote its field of fractions. Recall that $\mathbb{F}[X]$ is a unique factorization domain \cite{Lang2002}. We say that $P \in \mathbb{F}[X]$ \emph{contains} the variable $x \in X$ if $P$ has a nonzero term with a positive power of~$x$. For any $f \in \mathbb{F}(X)$ and $P, Q \in \mathbb{F}[X]$ with $Q \not\equiv 0$, we say that $f = \frac{P}{Q}$ is a \emph{canonical representation} of $f$ if $P$ and $Q$ are coprime. Furthermore, for any $f \in \mathbb{F}(X)$ and $x \in X$, we say that $f$ \emph{contains} $x$ if $P$ or $Q$ contains $x$ in a canonical representation $f = \frac{P}{Q}$. Since canonical representations are unique up to a nonzero constant factor, this notion is well defined.

\begin{definition}
For any field $\mathbb{F}$ and $f \in \mathbb{F}(X)$, let $\Var(f) \subseteq X$ denote the finite set of all the variables contained in $f$.
\end{definition}

Recall that $\mathbb{F}$-arithmetic expressions are the elements of $\mathbb{F}(X)$ obtained by evaluating an expression tree whose leaves are labeled by mutually distinct variables from $X$. Following \cite{StoRanDam2026}, we say that any expression tree whose evaluation gives an $\mathbb{F}$-arithmetic expression $f$ is a \emph{tree representation} of $f$. If a tree representation of $f$ respects the restrictions $\alpha \in \{\mathrm{NA}, \mathrm{OA}, \mathrm{AS}, \mathrm{AI}\}$ and $\beta \in \{\mathrm{NM}, \mathrm{OM}, \mathrm{MD}, \mathrm{MI}\}$, then we call it an \emph{$(\alpha, \beta)$-tree representation} of $f$. The following lemma from \cite{StoRanDam2026} shows that the variables contained in an $\mathbb{F}$-arithmetic expression are precisely the variables that appear in the leaves of any of its tree representations.

\begin{lemma}[\hspace{1sp}{\cite[Lemma~2.2]{StoRanDam2026}}]\label{leaves_lemma}
Let $\mathbb{F}$ be a field and let $T$ be a tree representation of an $\mathbb{F}$-arithmetic expression $f$. Then $T$ has the variable $x \in X$ in one of its leaves if and only if $x \in \Var(f)$.
\end{lemma}

We now present further results from \cite{StoRanDam2026} that are used in the subsequent sections. If $\operatorname{char}(\mathbb{F}) = 2$, then additive inversion does not change an $\mathbb{F}$-arithmetic expression, while subtraction coincides with addition. This yields the following observation.

\begin{lemma}[\hspace{1sp}{\cite[Proposition~3.1]{StoRanDam2026}}]\label{char_two_lemma}
Let $\mathbb{F}$ be a field such that $\operatorname{char}(\mathbb{F}) = 2$, let $\beta \in \{\mathrm{OM}, \mathrm{MD}, \linebreak \mathrm{MI}\}$, and let $f$ be an $\mathbb{F}$-arithmetic expression. Then the following statements are equivalent.
\begin{enumerate}[label=\textbf{(\arabic*)}]
\item The expression $f$ has an $(\mathrm{OA}, \beta)$-tree representation.
\item The expression $f$ has an $(\mathrm{AS}, \beta)$-tree representation.
\item The expression $f$ has an $(\mathrm{AI}, \beta)$-tree representation.
\end{enumerate}
\end{lemma}

For the fields $\mathbb{F}$ such that $\operatorname{char}(\mathbb{F}) \neq 2$, the situation is more involved. In this case, the connection between the restrictions OA, AS and AI is given by the next lemma.

\begin{lemma}[\hspace{1sp}{\cite[Claim~3.9]{StoRanDam2026}}]\label{sign_lemma}
Let $\mathbb{F}$ be a field such that $\operatorname{char}(\mathbb{F}) \neq 2$, let $\beta \in \{\mathrm{OM}, \mathrm{MD}, \mathrm{MI}\}$, and let $f$ be an $\mathbb{F}$-arithmetic expression with an $(\mathrm{AI}, \beta)$-tree representation. Then $f$ has an $(\mathrm{OA}, \beta)$-tree representation if and only if the expression $-f$ has no $(\mathrm{AS}, \beta)$-tree representation.
\end{lemma}

We now turn to the structure of $\mathbb{F}$-arithmetic expressions. Let $\mathbb{F}$ be a field and let $T$ be a tree representation of an $\mathbb{F}$-arithmetic expression. Following \cite{StoRanDam2026}, we can transform $T$ in three steps. First, we replace each subtraction $f - g$ with the addition $f + (-g)$ and each division $\frac{f}{g}$ with the multiplication $f \cdot \frac{1}{g}$, where $f, g \in \mathbb{F}(X)$ are given by the left and right subtree of the corresponding node, respectively. Second, by repeatedly applying the identities
\[
    -(f + g) = (-f) + (-g), \qquad -(fg) = (-f)g, \qquad -\frac{1}{f} = \frac{1}{-f} \qquad \mbox{and} \qquad -(-f) = f,
\]
we push all the additive inversions down towards the leaves until each of them lies directly above a leaf. We then regard each leaf labeled by a variable $x \in X$ together with an additive inversion directly above it as a single leaf labeled by $-x$. Third, we merge each maximal chain of consecutive additions into a single addition node with at least two children, and each maximal chain of consecutive multiplications and multiplicative inversions into a single multiplication node whose children are split into $k$ operands in the numerator and $\ell$ operands in the denominator, where $k + \ell \ge 2$ or $(k, \ell) = (0, 1)$. Here, all the double multiplicative inversions cancel out.

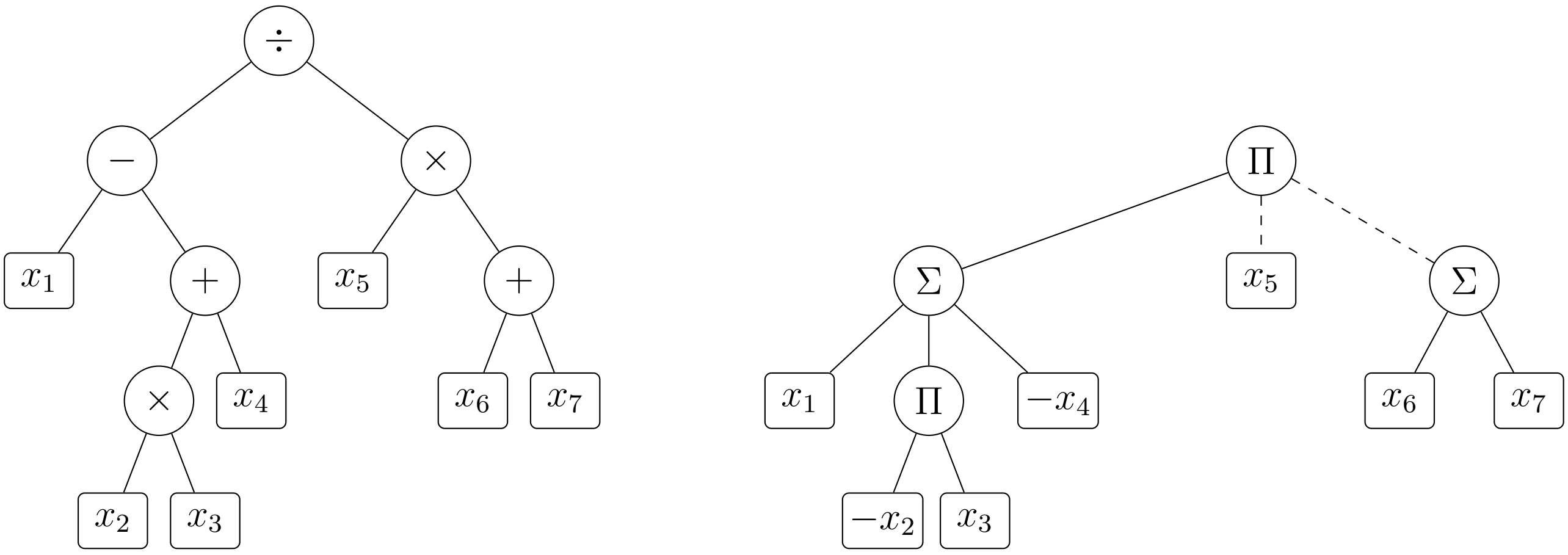
\begin{figure}[t]
\centering
\tikzset{
    op/.style={circle, draw, minimum size=7.5mm, inner sep=0pt},
    lf/.style={draw, rounded corners=2pt, minimum height=6mm, minimum width=7.5mm, inner sep=2pt}
}
\subfloat[A tree representation.]{
\begin{tikzpicture}[level distance=13mm, level 1/.style={sibling distance=34mm}, level 2/.style={sibling distance=18mm}, level 3/.style={sibling distance=10mm}]
\node[op] {$\div$}
    child {node[op] {$-$}
        child {node[lf] {$x_1$}}
        child {node[op] {$+$}
            child {node[op] {$\times$}
                child {node[lf] {$x_2$}}
                child {node[lf] {$x_3$}}}
            child {node[lf] {$x_4$}}}}
    child {node[op] {$\times$}
        child {node[lf] {$x_5$}}
        child {node[op] {$+$}
            child {node[lf] {$x_6$}}
            child {node[lf] {$x_7$}}}};
\end{tikzpicture}}
\hspace{1.5cm}
\subfloat[The transformed tree.]{
\begin{tikzpicture}[level distance=13mm, level 1/.style={sibling distance=22mm}, level 2/.style={sibling distance=14mm}, level 3/.style={sibling distance=10mm}]
\node[op] {$\Pi$}
    child[sibling distance=36mm] {node[op] {$\Sigma$}
        child {node[lf] {$x_1$}}
        child {node[op] {$\Pi$}
            child {node[lf] {$-x_2$}}
            child {node[lf] {$x_3$}}}
        child {node[lf] {$-x_4$}}}
    child {node[lf] {$x_5$} edge from parent[dashed]}
    child {node[op] {$\Sigma$}
        child {node[lf, solid] {$x_6$} edge from parent[solid]}
        child {node[lf, solid] {$x_7$} edge from parent[solid]}
        edge from parent[dashed]};
\end{tikzpicture}}
\caption{A tree representation of the $\mathbb{F}$-arithmetic expression $\frac{x_1 - (x_2 x_3 + x_4)}{x_5 (x_6 + x_7)}$ and the tree obtained from it by the described transformation. The dashed edges lead to the operands in the denominator.}
\label{fig_transform}
\end{figure}

In the obtained tree, the children of each addition node are leaves or multiplication nodes, while the children of each multiplication node are leaves or addition nodes. An example of this transformation is shown in Figure \ref{fig_transform}. The obtained structure leads to the notions of sum-type and product-type expressions, which correspond to the addition and multiplication nodes, respectively. For any field~$\mathbb{F}$, both a \emph{sum-type expression of depth zero} and a \emph{product-type expression of depth zero} are defined as any element of $\mathbb{F}(X)$ of the form $x$ or $-x$ for some $x \in X$. The sum-type and product-type expressions of positive depth can then be defined recursively as follows.

\begin{definition}[\hspace{1sp}{\cite[Definition~4.2]{StoRanDam2026}}]\label{sum_def}
Let $\mathbb{F}$ be a field and let $d \in \mathbb{N}$. A \emph{sum-type expression of depth~$d$} is an element $f \in \mathbb{F}(X)$ that can be written as $f = \sum_{i=1}^k f_i$, where $k \ge 2$ and $f_1, f_2, \ldots, f_k \in \mathbb{F}(X)$ are product-type expressions of depth at most $d-1$, at least one of which is of depth exactly $d-1$, such that the sets $\Var(f_1), \Var(f_2), \ldots, \Var(f_k)$ are mutually disjoint.
\end{definition}

\begin{definition}[\hspace{1sp}{\cite[Definition~4.3]{StoRanDam2026}}]\label{prod_def}
Let $\mathbb{F}$ be a field and let $d \in \mathbb{N}$. A \emph{product-type expression of depth~$d$} is an element $f \in \mathbb{F}(X)$ that can be written as
\[
    f = \frac{\prod_{i=1}^k f_i}{\prod_{i=1}^\ell g_i},
\]
where $k + \ell \ge 2$ or $(k, \ell) = (0, 1)$, while $f_1, \ldots, f_k, g_1, \ldots, g_\ell \in \mathbb{F}(X)$ are sum-type expressions of depth at most $d-1$, at least one of which is of depth exactly $d-1$, such that the sets $\Var(f_1), \ldots, \Var(f_k), \linebreak \Var(g_1), \ldots, \Var(g_\ell)$ are mutually disjoint.
\end{definition}

More generally, an element of $\mathbb{F}(X)$ is a \emph{sum-type} (resp.\ \emph{product-type}) \emph{expression} if it is a sum-type (resp.\ product-type) expression of some depth $d \in \mathbb{N}_0$. The following lemma shows that these two notions cover all the $\mathbb{F}$-arithmetic expressions.

\begin{lemma}[\hspace{1sp}{\cite[Lemma~4.4]{StoRanDam2026}}]\label{type_lemma}
Let $\mathbb{F}$ be a field and let $f \in \mathbb{F}(X)$. Then $f$ is an $\mathbb{F}$-arithmetic expression if and only if $f$ is a sum-type or a product-type expression.
\end{lemma}

\noindent We also need the following result.

\begin{theorem}[\hspace{1sp}{\cite[Corollary~4.7]{StoRanDam2026}}]\label{type_th}
For any field $\mathbb{F}$, a sum-type expression of positive depth and a product-type expression of positive depth are not equal.
\end{theorem}

Theorem \ref{type_th} shows that sum-type and product-type expressions of positive depth never coincide. Together with Lemma \ref{type_lemma}, this implies that each $\mathbb{F}$-arithmetic expression that is not of the form $x$ or $-x$, where $x \in X$, is either a sum-type expression of positive depth or a product-type expression of positive depth, but not both. Furthermore, the decompositions from Definitions \ref{sum_def} and \ref{prod_def} are essentially unique, as shown by the following two structural decomposition theorems. Here, we say that two elements $f, g \in \mathbb{F}(X)$ are \emph{equal up to sign} if $f = g$ or $f = -g$.

\begin{theorem}[\hspace{1sp}{\cite[Theorem~4.5]{StoRanDam2026}}]\label{sum_th}
Let $\mathbb{F}$ be a field, and let $\sum_{i=1}^{k_1} f_{1,i}$ and $\sum_{i=1}^{k_2} f_{2,i}$ be two sum-type expressions of positive depth, where $k_1, k_2 \ge 2$ and $f_{1,1}, \ldots, f_{1,k_1}, f_{2,1}, \ldots, f_{2,k_2} \in \mathbb{F}(X)$ are product-type expressions such that:
\begin{enumerate}[label=\textbf{(\roman*)}]
\item $\Var(f_{1,1}), \Var(f_{1,2}), \ldots, \Var(f_{1,k_1})$ are mutually disjoint; and
\item $\Var(f_{2,1}), \Var(f_{2,2}), \ldots, \Var(f_{2,k_2})$ are mutually disjoint.
\end{enumerate}
Then $\sum_{i=1}^{k_1} f_{1,i} = \sum_{i=1}^{k_2} f_{2,i}$ if and only if $k_1 = k_2$ and there is a permutation $\pi \in S_{k_1}$ such that $f_{2,\pi(i)} = f_{1,i}$ for every $i \in \{1, 2, \ldots, k_1\}$.
\end{theorem}

\begin{theorem}[\hspace{1sp}{\cite[Theorem~4.6]{StoRanDam2026}}]\label{product_th}
Let $\mathbb{F}$ be a field, and let
\[
    h_1 \coloneqq \frac{\prod_{i=1}^{k_1} f_{1,i}}{\prod_{i=1}^{\ell_1} g_{1,i}} \quad \mbox{and} \quad h_2 \coloneqq \frac{\prod_{i=1}^{k_2} f_{2,i}}{\prod_{i=1}^{\ell_2} g_{2,i}}
\]
be two product-type expressions of positive depth, where $k_i + \ell_i \ge 2$ or $(k_i, \ell_i) = (0, 1)$ for each $i \in \{1, 2\}$, while $f_{1,1}, \ldots, f_{1,k_1}, g_{1,1}, \ldots, g_{1,\ell_1}, f_{2,1}, \ldots, f_{2,k_2}, g_{2,1}, \ldots, g_{2,\ell_2} \in \mathbb{F}(X)$ are sum-type expressions such that:
\begin{enumerate}[label=\textbf{(\roman*)}]
\item $\Var(f_{1,1}), \ldots, \Var(f_{1,k_1}), \Var(g_{1,1}), \ldots, \Var(g_{1,\ell_1})$ are mutually disjoint; and
\item $\Var(f_{2,1}), \ldots, \Var(f_{2,k_2}), \Var(g_{2,1}), \ldots, \Var(g_{2,\ell_2})$ are mutually disjoint.
\end{enumerate}
Then $h_1$ and $h_2$ are equal up to sign if and only if $(k_1, \ell_1) = (k_2, \ell_2)$ and there exist permutations $\pi \in S_{k_1}$ and $\sigma \in S_{\ell_1}$ such that $f_{2,\pi(i)}$ and $f_{1,i}$ are equal up to sign for every $i \in \{1, 2, \ldots, k_1\}$ and $g_{2,\sigma(i)}$ and $g_{1,i}$ are equal up to sign for every $i \in \{1, 2, \ldots, \ell_1\}$.
\end{theorem}

Theorem \ref{sum_th} shows that the summands of a sum-type expression of positive depth are uniquely determined, while Theorem \ref{product_th} shows that the factors of a product-type expression of positive depth are uniquely determined up to sign.

We now introduce some notation concerning equivalence up to relabeling.

\begin{definition}
For any field $\mathbb{F}$ and $\mathbb{F}$-arithmetic expressions $f$ and $g$, we write $f \cong g$ if $f$ and $g$ are equivalent up to relabeling. Moreover, we write $f \cong_{\pm} g$ if $f \cong g$ or $f \cong -g$, in which case we say that $f$ and $g$ are \emph{equivalent up to relabeling and sign}.
\end{definition}

Let $\operatorname{Sym}(X)$ denote the group of all the permutations of $X$. Recall that for any field $\mathbb{F}$, each $\varphi \in \operatorname{Sym}(X)$ gives rise to a unique automorphism of $\mathbb{F}(X)$ that fixes $\mathbb{F}$ elementwise and maps $x$ to $\varphi(x)$ for every $x \in X$, where $x$ and $\varphi(x)$ are regarded as elements of $\mathbb{F}(X)$. By abuse of notation, for any $f \in \mathbb{F}(X)$, we let $\varphi(f)$ denote the image of $f$ under this automorphism. Thus, for any $\mathbb{F}$-arithmetic expressions $f$ and $g$, we have $f \cong g$ if and only if $\varphi(f) = g$ for some $\varphi \in \operatorname{Sym}(X)$. Clearly, both $\cong$ and $\cong_{\pm}$ are equivalence relations on the set of $\mathbb{F}$-arithmetic expressions.

Now, let $\mathbb{F}$ be a field, let $f$ be an $\mathbb{F}$-arithmetic expression and let $\varphi \in \operatorname{Sym}(X)$. By replacing each variable $x$ in the leaves of a tree representation of $f$ with $\varphi(x)$, we obtain a tree representation of $\varphi(f)$. Therefore, for any $\alpha \in \{ \mathrm{OA}, \mathrm{AS}, \mathrm{AI}\}$ and $\beta \in \{ \mathrm{OM}, \mathrm{MD}, \mathrm{MI}\}$, if $f$ has an $(\alpha, \beta)$-tree representation, then so does $\varphi(f)$. Moreover, Lemma \ref{leaves_lemma} implies that $\Var(\varphi(f)) = \varphi(\Var(f))$, hence $|\Var(\varphi(f))| = |\Var(f)|$. Thus, the numbers that we wish to compute can be defined as follows.

\begin{definition}\label{sol_def}
For any field $\mathbb{F}$, $n \in \mathbb{N}$, $\alpha \in \{\mathrm{OA}, \mathrm{AS}, \mathrm{AI}\}$ and $\beta \in \{\mathrm{OM}, \mathrm{MD}, \mathrm{MI}\}$, let $\Sol_n(\mathbb{F}; \alpha, \beta)$ be the number of equivalence classes of $\cong$ whose elements $f$ have an $(\alpha, \beta)$-tree representation and satisfy $|\Var(f)| = n$.
\end{definition}

In terms of Definition \ref{sol_def}, the nine nontrivial counting problems from Problem \ref{main_problem} ask to determine $\Sol_n(\mathbb{F}; \alpha, \beta)$ for all the possible choices of $\mathbb{F}$, $n$, $\alpha$ and $\beta$.

\section{Structural results}\label{sc_main}

In this section, we obtain the structural results concerning equivalence up to relabeling that our algorithm relies on. We begin by using Lemmas \ref{char_two_lemma} and \ref{sign_lemma} to relate the counting problems corresponding to the restrictions OA, AS and AI.

\begin{proposition}\label{oa_as_ai_prop}
Let $\mathbb{F}$ be a field, let $n \in \mathbb{N}$ and let $\beta \in \{\mathrm{OM}, \mathrm{MD}, \mathrm{MI}\}$. If $\operatorname{char}(\mathbb{F}) = 2$, then
\[
    \Sol_n(\mathbb{F}; \mathrm{OA}, \beta) = \Sol_n(\mathbb{F}; \mathrm{AS}, \beta) = \Sol_n(\mathbb{F}; \mathrm{AI}, \beta),
\]
while if $\operatorname{char}(\mathbb{F}) \neq 2$, then
\[
    \Sol_n(\mathbb{F}; \mathrm{AI}, \beta) = \Sol_n(\mathbb{F}; \mathrm{AS}, \beta) + \Sol_n(\mathbb{F}; \mathrm{OA}, \beta).
\]
\end{proposition}

\begin{proof}
The case $\operatorname{char}(\mathbb{F}) = 2$ follows directly from Lemma \ref{char_two_lemma}, so suppose that $\operatorname{char}(\mathbb{F}) \neq 2$. Let $\mathcal{R}$ be the set of the $\mathbb{F}$-arithmetic expressions $f$ with an $(\mathrm{AI}, \beta)$-tree representation such that $|\Var(f)| = n$, and let $\mathcal{D}$ and $\mathcal{P}$ be the analogous sets for the restrictions $(\mathrm{AS}, \beta)$ and $(\mathrm{OA}, \beta)$, respectively. Clearly, $\mathcal{P} \subseteq \mathcal{D} \subseteq \mathcal{R}$. Also, let $\mathcal{A} = \mathcal{R} \setminus \mathcal{D}$. By the observations from Section \ref{sc_preliminaries}, each of $\mathcal{R}$, $\mathcal{D}$, $\mathcal{P}$ and $\mathcal{A}$ is a union of equivalence classes of $\cong$. Moreover, the numbers of equivalence classes contained in $\mathcal{R}$, $\mathcal{D}$ and $\mathcal{P}$ are $\Sol_n(\mathbb{F}; \mathrm{AI}, \beta)$, $\Sol_n(\mathbb{F}; \mathrm{AS}, \beta)$ and $\Sol_n(\mathbb{F}; \mathrm{OA}, \beta)$, respectively. Therefore, it suffices to show that $\mathcal{A}$ and $\mathcal{P}$ contain the same number of equivalence classes.

Let $I \colon \mathcal{R} \to \mathcal{R}$ be the mapping given by $I(f) = -f$, which is well defined since the additive inverse of an $\mathbb{F}$-arithmetic expression with an $(\mathrm{AI}, \beta)$-tree representation also has such a tree representation. Clearly, $I$ is an involution without fixed points. By Lemma \ref{sign_lemma}, for any $f \in \mathcal{R}$, we have $f \in \mathcal{P}$ if and only if $I(f) \in \mathcal{A}$, hence $I(\mathcal{P}) = \mathcal{A}$. Moreover, $f \cong g$ if and only if $I(f) \cong I(g)$, for any $f, g \in \mathcal{R}$, so $I$ maps each equivalence class of $\cong$ contained in $\mathcal{P}$ onto an equivalence class of $\cong$ contained in $\mathcal{A}$. Therefore, $\mathcal{P}$ and $\mathcal{A}$ contain the same number of equivalence classes.
\end{proof}

The relations from Proposition \ref{oa_as_ai_prop} also hold for the numbers of $\mathbb{F}$-arithmetic expressions in $n$ given distinct variables under the corresponding restrictions, as shown in \cite{StoRanDam2026}. In view of Table \ref{tab_trivial} and Proposition \ref{oa_as_ai_prop}, to solve Problem \ref{main_problem}, it suffices to determine $\Sol_n(\mathbb{F}; \mathrm{OA}, \beta)$ for any field $\mathbb{F}$ and $\Sol_n(\mathbb{F}; \mathrm{AI}, \beta)$ for any field $\mathbb{F}$ such that $\operatorname{char}(\mathbb{F}) \neq 2$, where $\beta \in \{\mathrm{OM}, \mathrm{MD}, \mathrm{MI}\}$. We proceed with three propositions that mirror Theorems \ref{type_th}--\ref{product_th} in the setting of equivalence up to relabeling.

\begin{proposition}\label{type_rel_prop}
For any field $\mathbb{F}$, a sum-type expression of positive depth and a product-type expression of positive depth are not equivalent up to relabeling and sign.
\end{proposition}

\begin{proof}
Let $f$ be a sum-type (resp.\ product-type) expression of depth $d \in \mathbb{N}_0$ and let $\varphi \in \operatorname{Sym}(X)$. It is straightforward to verify that $\varphi(f)$ and $-f$ are also sum-type (resp.\ product-type) expressions of depth $d$. The result now follows from Theorem \ref{type_th}.
\end{proof}

\begin{proposition}\label{sum_rel_prop}
Let $\mathbb{F}$ be a field, and let $\sum_{i=1}^{k_1} f_{1,i}$ and $\sum_{i=1}^{k_2} f_{2,i}$ be two sum-type expressions of positive depth, where $k_1, k_2 \ge 2$ and $f_{1,1}, \ldots, f_{1,k_1}, f_{2,1}, \ldots, f_{2,k_2} \in \mathbb{F}(X)$ are product-type expressions such that:
\begin{enumerate}[label=\textbf{(\roman*)}]
\item $\Var(f_{1,1}), \Var(f_{1,2}), \ldots, \Var(f_{1,k_1})$ are mutually disjoint; and
\item $\Var(f_{2,1}), \Var(f_{2,2}), \ldots, \Var(f_{2,k_2})$ are mutually disjoint.
\end{enumerate}
Then $\sum_{i=1}^{k_1} f_{1,i} \cong \sum_{i=1}^{k_2} f_{2,i}$ if and only if $k_1 = k_2$ and there is a permutation $\pi \in S_{k_1}$ such that $f_{2,\pi(i)} \cong f_{1,i}$ for every $i \in \{1, 2, \ldots, k_1\}$.
\end{proposition}

\begin{proof}
We first prove sufficiency. Since $f_{2,\pi(i)} \cong f_{1,i}$ for every $i \in \{1, 2, \ldots, k_1\}$, while the sets $\Var(f_{i,1}), \Var(f_{i,2}), \ldots, \Var(f_{i,k_i})$ are mutually disjoint for each $i \in \{ 1, 2 \}$, there exists a $\varphi \in \operatorname{Sym}(X)$ such that $\varphi(f_{1,i}) = f_{2,\pi(i)}$ for every $i \in \{1, 2, \ldots, k_1\}$. This yields $\varphi\left(\sum_{i=1}^{k_1} f_{1,i}\right) = \sum_{i=1}^{k_1} f_{2,i}$, hence $\sum_{i=1}^{k_1} f_{1,i} \cong \sum_{i=1}^{k_1} f_{2,i}$.

To prove necessity, suppose that $\varphi\left(\sum_{i=1}^{k_1} f_{1,i}\right) = \sum_{i=1}^{k_2} f_{2,i}$ for some $\varphi \in \operatorname{Sym}(X)$. Then
\[
    \sum_{i=1}^{k_1} \varphi(f_{1,i}) = \sum_{i=1}^{k_2} f_{2,i},
\]
where $\varphi(f_{1,1}), \varphi(f_{1,2}), \ldots, \varphi(f_{1,k_1})$ are clearly product-type expressions with mutually disjoint sets of contained variables. The result now follows from Theorem \ref{sum_th}.
\end{proof}

The next proposition can be proved analogously to Proposition \ref{sum_rel_prop}, with Theorem \ref{product_th} used in place of Theorem \ref{sum_th}.

\begin{proposition}\label{product_rel_prop}
Let $\mathbb{F}$ be a field, and let
\[
    h_1 \coloneqq \frac{\prod_{i=1}^{k_1} f_{1,i}}{\prod_{i=1}^{\ell_1} g_{1,i}} \quad \mbox{and} \quad h_2 \coloneqq \frac{\prod_{i=1}^{k_2} f_{2,i}}{\prod_{i=1}^{\ell_2} g_{2,i}}
\]
be two product-type expressions of positive depth, where $k_i + \ell_i \ge 2$ or $(k_i, \ell_i) = (0, 1)$ for each $i \in \{1, 2\}$, while $f_{1,1}, \ldots, f_{1,k_1}, g_{1,1}, \ldots, g_{1,\ell_1}, f_{2,1}, \ldots, f_{2,k_2}, g_{2,1}, \ldots, g_{2,\ell_2} \in \mathbb{F}(X)$ are sum-type expressions such that:
\begin{enumerate}[label=\textbf{(\roman*)}]
\item $\Var(f_{1,1}), \ldots, \Var(f_{1,k_1}), \Var(g_{1,1}), \ldots, \Var(g_{1,\ell_1})$ are mutually disjoint; and
\item $\Var(f_{2,1}), \ldots, \Var(f_{2,k_2}), \Var(g_{2,1}), \ldots, \Var(g_{2,\ell_2})$ are mutually disjoint.
\end{enumerate}
Then $h_1 \cong_{\pm} h_2$ if and only if $(k_1, \ell_1) = (k_2, \ell_2)$ and there exist permutations $\pi \in S_{k_1}$ and $\sigma \in S_{\ell_1}$ such that $f_{2,\pi(i)} \cong_{\pm} f_{1,i}$ for every $i \in \{1, 2, \ldots, k_1\}$ and $g_{2,\sigma(i)} \cong_{\pm} g_{1,i}$ for every $i \in \{1, 2, \ldots, \ell_1\}$.
\end{proposition}

We now introduce neutral $\mathbb{F}$-arithmetic expressions, which play an important role in the derivation of the counting algorithm.

\begin{definition}
Let $\mathbb{F}$ be a field such that $\operatorname{char}(\mathbb{F}) \neq 2$. An $\mathbb{F}$-arithmetic expression $f$ is \emph{neutral} if $f \cong -f$.
\end{definition}

Clearly, for any field $\mathbb{F}$ such that $\operatorname{char}(\mathbb{F}) \neq 2$, each equivalence class of $\cong_{\pm}$, and thus also of $\cong$, consists either solely of neutral expressions or solely of non-neutral expressions. Moreover, no expression of the form $x$ or $-x$, where $x \in X$, is neutral. Next, we introduce the multiplicity of a product-type expression up to relabeling as a summand of a sum-type expression of positive depth. This notion is well defined by Theorem \ref{sum_th}.

\begin{definition}
Let $\mathbb{F}$ be a field, and let $f = \sum_{i=1}^k f_i$ be a sum-type expression of positive depth, where $k \ge 2$ and $f_1, f_2, \ldots, f_k \in \mathbb{F}(X)$ are product-type expressions with mutually disjoint sets of contained variables. For any product-type expression $h \in \mathbb{F}(X)$, let
\[
    \mu(f, h) \coloneqq \left| \{ i \in \{1, 2, \ldots, k\} : f_i \cong h \} \right|.
\]
\end{definition}

In terms of $\mu$, Proposition \ref{sum_rel_prop} states that for any field $\mathbb{F}$ and sum-type expressions $f, g \in \mathbb{F}(X)$ of positive depth, we have $f \cong g$ if and only if $\mu(f, h) = \mu(g, h)$ for every product-type expression $h \in \mathbb{F}(X)$. This leads to the following characterization of neutrality for sum-type expressions of positive depth.

\begin{theorem}\label{sum_neutral_th}
Let $\mathbb{F}$ be a field such that $\operatorname{char}(\mathbb{F}) \neq 2$, and let $f$ be a sum-type expression of positive depth. Then $f$ is neutral if and only if $\mu(f, h) = \mu(f, -h)$ for every product-type expression $h \in \mathbb{F}(X)$.
\end{theorem}

\begin{proof}
Let $f = \sum_{i=1}^k f_i$, where $k \ge 2$ and $f_1, f_2, \ldots, f_k \in \mathbb{F}(X)$ are product-type expressions with mutually disjoint sets of contained variables. Then $-f = \sum_{i=1}^k (-f_i)$, where $-f_1, -f_2, \ldots, -f_k$ are also product-type expressions with mutually disjoint sets of contained variables. Since $-f_i \cong h$ holds if and only if $f_i \cong -h$, for every $i \in \{1, 2, \ldots, k\}$, we get $\mu(-f, h) = \mu(f, -h)$ for every product-type expression $h \in \mathbb{F}(X)$. The result now follows from Proposition \ref{sum_rel_prop}.
\end{proof}

Note that the condition from Theorem \ref{sum_neutral_th} trivially holds for each neutral product-type expression~$h$, since $h \cong -h$. Thus, for any field $\mathbb{F}$ such that $\operatorname{char}(\mathbb{F}) \neq 2$, a sum-type expression $f$ of positive depth is neutral if and only if $\mu(f, h) = \mu(f, -h)$ holds for each of its non-neutral summands~$h$. Finally, neutrality for product-type expressions of positive depth can be characterized in terms of their factors as follows.

\begin{theorem}\label{product_neutral_th}
Let $\mathbb{F}$ be a field such that $\operatorname{char}(\mathbb{F}) \neq 2$, and let $f \coloneqq \frac{\prod_{i=1}^k f_i}{\prod_{i=1}^\ell g_i}$ be a product-type expression of positive depth, where $k + \ell \ge 2$ or $(k, \ell) = (0, 1)$, while $f_1, \ldots, f_k, g_1, \ldots, g_\ell \in \mathbb{F}(X)$ are sum-type expressions with mutually disjoint sets of contained variables. Then $f$ is neutral if and only if at least one of $f_1, \ldots, f_k, g_1, \ldots, g_\ell$ is neutral.
\end{theorem}

\begin{proof}
We first prove sufficiency. Suppose that $h \in \{f_1, \ldots, f_k, g_1, \ldots, g_\ell\}$ is neutral. Since $h \cong -h$, there exists a $\varphi \in \operatorname{Sym}(X)$ such that $\varphi(h) = -h$ and $\varphi$ fixes all the variables outside $\Var(h)$. The sets $\Var(f_1), \ldots, \Var(f_k), \Var(g_1), \ldots, \Var(g_\ell)$ are mutually disjoint, so $\varphi$ fixes all the factors of $f$ other than $h$. This yields $\varphi(f) = -f$, hence $f$ is neutral.

To prove necessity, suppose that $\varphi(f) = -f$ for some $\varphi \in \operatorname{Sym}(X)$. Then
\[
    \varphi(f) = \frac{\prod_{i=1}^k \varphi(f_i)}{\prod_{i=1}^\ell \varphi(g_i)} \quad \mbox{and} \quad f = \frac{\prod_{i=1}^k f_i}{\prod_{i=1}^\ell g_i}
\]
are equal up to sign, where $\varphi(f_1), \ldots, \varphi(f_k), \varphi(g_1), \ldots, \varphi(g_\ell)$ are clearly sum-type expressions with mutually disjoint sets of contained variables. Thus, Theorem \ref{product_th} yields permutations $\pi \in S_k$ and $\sigma \in S_\ell$, together with signs $\varepsilon_1, \ldots, \varepsilon_k, \delta_1, \ldots, \delta_\ell \in \{-1, 1\}$, such that $\varphi(f_i) = \varepsilon_i f_{\pi(i)}$ for every $i \in \{1, 2, \ldots, k\}$ and $\varphi(g_i) = \delta_i g_{\sigma(i)}$ for every $i \in \{1, 2, \ldots, \ell\}$.

Since $-f = \varphi(f) = \varepsilon_1 \cdots \varepsilon_k \delta_1 \cdots \delta_\ell f$ and $\operatorname{char}(\mathbb{F}) \neq 2$, we have $\varepsilon_1 \cdots \varepsilon_k \delta_1 \cdots \delta_\ell = -1$. Therefore, $\pi$ or $\sigma$ has a cycle whose corresponding signs have product $-1$. If $(i_1, i_2, \ldots, i_r)$ is such a cycle of $\pi$, with $\pi(i_j) = i_{j+1}$ for every $j \in \{1, 2, \ldots, r-1\}$ and $\pi(i_r) = i_1$, then $\varphi^r(f_{i_1}) = \varepsilon_{i_1} \varepsilon_{i_2} \cdots \varepsilon_{i_r} f_{i_1} = -f_{i_1}$, so $f_{i_1}$ is neutral. The proof can be carried out analogously if $\sigma$ has a cycle whose corresponding signs have product $-1$.
\end{proof}

\noindent
We illustrate Theorems \ref{sum_neutral_th} and \ref{product_neutral_th} with the following example.

\begin{example}
Let $\mathbb{F}$ be a field such that $\operatorname{char}(\mathbb{F}) \neq 2$. Then $x_1 - x_2$, $x_1 x_2 - x_3 x_4$ and $\frac{x_1 x_2 + x_3}{x_4 - x_5}$ are neutral, while $x_1 + x_2 - x_3$, $x_1 x_2 - x_3$ and $\frac{x_1 + x_2}{x_3}$ are not. Furthermore, $x_1 x_2 - x_3 x_4 + (x_5 - x_6) x_7 + x_8 - x_9$ is neutral, while $x_1 x_2 - x_3 x_4 + (x_5 + x_6) x_7 + x_8 - x_9$ is not. \hfill $\diamondsuit$
\end{example}

\section{Recurrence relations}\label{sc_recurrences}

In this section, we derive recurrence relations for the numbers $\Sol_n(\mathbb{F}; \alpha, \beta)$. By Proposition \ref{oa_as_ai_prop}, it suffices to consider $\Sol_n(\mathbb{F}; \mathrm{OA}, \beta)$ for any field $\mathbb{F}$ and $\Sol_n(\mathbb{F}; \mathrm{AI}, \beta)$ for any field $\mathbb{F}$ such that $\operatorname{char}(\mathbb{F}) \neq 2$, where $\beta \in \{\mathrm{OM}, \mathrm{MD}, \mathrm{MI}\}$. In this setting, we refer to an $\mathbb{F}$-arithmetic expression with an $(\alpha, \beta)$-tree representation as an \emph{$(\alpha, \beta)$-expression}. Recall from Section \ref{sc_preliminaries} that each equivalence class of $\cong$ that contains an $(\alpha, \beta)$-expression consists solely of $(\alpha, \beta)$-expressions. Moreover, we define the \emph{weight} of an equivalence class of $\cong$ or $\cong_{\pm}$ as the number of variables contained in the expressions from that class.

\begin{definition}
For any field $\mathbb{F}$, $\alpha \in \{\mathrm{OA}, \mathrm{AI}\}$, $\beta \in \{\mathrm{OM}, \mathrm{MD}, \mathrm{MI}\}$ and $k \in \mathbb{N}$, let $s_k$ (resp.\ $p_k$) be the number of equivalence classes of $\cong$ of weight $k$ that contain a sum-type (resp.\ product-type) $(\alpha, \beta)$-expression.
\end{definition}

Although $s_k$ and $p_k$ depend on $\mathbb{F}$, $\alpha$ and $\beta$, we omit them from this notation, since they will always be fixed in the statements where these numbers appear. In addition, for short, we denote the sequences $(s_i)_{i \in \mathbb{N}}$ and $(p_i)_{i \in \mathbb{N}}$ by $s$ and $p$, respectively. The recurrence relations that we derive for these numbers rely on counting colored partitions of integers. Recall that a \emph{partition} of $k \in \mathbb{N}_0$ is a multiset of positive integers, called \emph{parts}, whose sum is $k$.

\begin{definition}
For any sequence $w = (w_i)_{i \in \mathbb{N}}$ of nonnegative integers and $k \in \mathbb{N}_0$, let $m_k(w)$ be the number of partitions of $k$ in which each part $i$ is assigned one of $w_i$ colors, where two such partitions are considered equal if they consist of the same colored parts. Moreover, for any $k \in \mathbb{N}$, let $\overline{m}_k(w) \coloneqq m_k(w) - w_k$.
\end{definition}

Note that for any sequence $w = (w_i)_{i \in \mathbb{N}}$ of nonnegative integers and any $k \in \mathbb{N}$, a partition counted by $m_k(w)$ has no part equal to $i \in \mathbb{N}$ whenever $w_i = 0$, while $\overline{m}_k(w)$ is the number of partitions counted by $m_k(w)$ that have at least two parts. Moreover, $m_0(w) = 1$, and $\overline{m}_k(w)$ depends only on $w_1, w_2, \ldots, w_{k-1}$. The following result forms the basis of our recurrence relations.

\begin{proposition}\label{s_prop}
Let $\mathbb{F}$ be a field, let $\alpha \in \{\mathrm{OA}, \mathrm{AI}\}$ and let $\beta \in \{\mathrm{OM}, \mathrm{MD}, \mathrm{MI}\}$. Then for any $k \ge 2$, we have $\Sol_k(\mathbb{F}; \alpha, \beta) = s_k + p_k$ and $s_k = \overline{m}_k(p)$.
\end{proposition}

\begin{proof}
By Lemma \ref{type_lemma} and Proposition \ref{type_rel_prop}, each equivalence class of $\cong$ of weight $k \ge 2$ consists solely of sum-type or solely of product-type expressions of positive depth, which gives $\Sol_k(\mathbb{F}; \alpha, \beta) = s_k + p_k$.

Now, we prove $s_k = \overline{m}_k(p)$. For every $i \in \mathbb{N}$, we regard the $p_i$ equivalence classes of $\cong$ of weight~$i$ that contain a product-type $(\alpha, \beta)$-expression as the colors for the part~$i$. By Proposition \ref{sum_rel_prop}, the equivalence classes of $\cong$ of weight $k$ that contain a sum-type $(\alpha, \beta)$-expression then correspond bijectively to the colored partitions of $k$ counted by $\overline{m}_k(p)$, where the class of $\sum_{i=1}^r f_i$, with $r \ge 2$ and $f_1, f_2, \ldots, f_r$ being product-type $(\alpha, \beta)$-expressions with mutually disjoint sets of contained variables, is mapped to the colored partition with the parts $|\Var(f_1)|, |\Var(f_2)|, \ldots, |\Var(f_r)|$ colored by the classes of $f_1, f_2, \ldots, f_r$, respectively. Thus, $s_k = \overline{m}_k(p)$.
\end{proof}

In what follows, for any sequence $w = (w_i)_{i \in \mathbb{N}}$ of nonnegative integers, we denote the sequence $(2 w_i)_{i \in \mathbb{N}}$ by $2w$. Moreover, we use $[\![\cdot]\!]$ to denote the Iverson bracket, i.e.,
\[
    [\![\mathcal{P}]\!] = \begin{cases}
        1, & \mbox{if } \mathcal{P} \mbox{ holds},\\
        0, & \mbox{otherwise},
    \end{cases}
\]
for any statement $\mathcal{P}$.

\subsection{The restriction OA}\label{sc_oa}

In this subsection, we complete the recurrence relations for the case $\alpha = \mathrm{OA}$. Let $\mathbb{F}$ be a field and let $\beta \in \{\mathrm{OM}, \mathrm{MD}, \mathrm{MI}\}$. If $\operatorname{char}(\mathbb{F}) = 2$, then $-f = f$ for any $f \in \mathbb{F}(X)$. If $\operatorname{char}(\mathbb{F}) \neq 2$, then by Lemma~\ref{sign_lemma}, the additive inverse of an $(\mathrm{OA}, \beta)$-expression is not an $(\mathrm{OA}, \beta)$-expression, hence $f \cong -g$ cannot hold for any two $(\mathrm{OA}, \beta)$-expressions $f$ and $g$. Therefore, regardless of $\operatorname{char}(\mathbb{F})$, the relations $\cong$ and $\cong_{\pm}$ coincide on the set of $(\mathrm{OA}, \beta)$-expressions. This leads to the following result.

\begin{proposition}\label{oa_prop}
Let $\mathbb{F}$ be a field and let $\beta \in \{\mathrm{OM}, \mathrm{MD}, \mathrm{MI}\}$. Then for $\alpha = \mathrm{OA}$ and any $k \ge 2$, we have
\begin{equation}\label{oa_eq}
    p_k = \begin{cases}
        \overline{m}_k(s), & \mbox{if } \beta = \mathrm{OM},\\
        \overline{m}_k(s) + \sum_{i=1}^{k-1} m_i(s) \, m_{k-i}(s), & \mbox{if } \beta = \mathrm{MD},\\
        s_k + \overline{m}_k(2s), & \mbox{if } \beta = \mathrm{MI}.
    \end{cases}
\end{equation}
\end{proposition}

\begin{proof}
For every $i \in \mathbb{N}$, we regard the $s_i$ equivalence classes of $\cong$ of weight $i$ that contain a sum-type $(\mathrm{OA}, \beta)$-expression as the colors for the part $i$. Since the relations $\cong$ and $\cong_{\pm}$ coincide on the set of $(\mathrm{OA}, \beta)$-expressions, Proposition \ref{product_rel_prop} implies, similarly to the proof of Proposition \ref{s_prop}, that the equivalence classes of $\cong$ of weight $k$ that contain a product-type $(\mathrm{OA}, \beta)$-expression correspond bijectively to the choices of a colored partition for the numerator and a colored partition for the denominator, whose parts sum up to $k$ in total. We now split the proof into three cases depending on $\beta$.

\bigskip\noindent
\textbf{Case 1:} $\beta = \mathrm{OM}$.

In this case, the denominator is empty and the numerator has at least two parts, which directly gives $p_k = \overline{m}_k(s)$.

\bigskip\noindent
\textbf{Case 2:} $\beta = \mathrm{MD}$.

In this case, either the denominator is empty and the numerator has at least two parts, or the numerator and the denominator are nonempty colored partitions of $i$ and $k - i$, respectively, for some $i \in \{1, 2, \ldots, k-1\}$. In the former situation, we get $\overline{m}_k(s)$ equivalence classes, while in the latter, we get $\sum_{i=1}^{k-1} m_i(s) \, m_{k-i}(s)$ of them, hence $p_k = \overline{m}_k(s) + \sum_{i=1}^{k-1} m_i(s) \, m_{k-i}(s)$.

\bigskip\noindent
\textbf{Case 3:} $\beta = \mathrm{MI}$.

In this case, either the numerator is empty and the denominator has one part, or the numerator and the denominator have at least two parts in total. In the former situation, we get $s_k$ equivalence classes. In the latter situation, for every $i \in \mathbb{N}$, we consider the $2 s_i$ ordered pairs consisting of an equivalence class of $\cong$ of weight $i$ that contains a sum-type $(\mathrm{OA}, \mathrm{MI})$-expression and a flag indicating whether the corresponding factor lies in the numerator or the denominator, and regard these pairs as the new colors for the part $i$. Then the colored partitions for the numerator and the denominator merge into a single colored partition of $k$ with at least two parts, so we get $\overline{m}_k(2s)$ equivalence classes. Therefore, $p_k = s_k + \overline{m}_k(2s)$.
\end{proof}

For $\alpha = \mathrm{OA}$, the initial values are
\[
    s_1 = 1 \quad \mbox{and} \quad p_1 = 1 + [\![\beta = \mathrm{MI}]\!].
\]
Indeed, each $(\mathrm{OA}, \beta)$-expression with exactly one contained variable is of the form $x$ or, if $\beta = \mathrm{MI}$, of the form $\frac{1}{x}$, for some $x \in X$. In particular, $\Sol_1(\mathbb{F}; \mathrm{OA}, \beta) = p_1$. Propositions \ref{s_prop} and \ref{oa_prop}, together with the initial values $s_1$ and $p_1$, can now be used to compute $\Sol_n(\mathbb{F}; \mathrm{OA}, \beta)$ for every $n \in \mathbb{N}$. Since neither these recurrence relations nor the initial values depend on $\mathbb{F}$, the numbers $\Sol_n(\mathbb{F}; \mathrm{OA}, \beta)$ do not depend on $\mathbb{F}$ either.

For $(\alpha, \beta) = (\mathrm{OA}, \mathrm{OM})$, it is straightforward to prove that $s_k = p_k$ for every $k \in \mathbb{N}$, hence $\Sol_k(\mathbb{F}; \mathrm{OA}, \mathrm{OM}) = 2 s_k$ with $s_k = \overline{m}_k(s)$ for every $k \ge 2$. These are precisely the recurrence relations for the numbers of essentially series and essentially parallel networks with $k$ unlabeled edges \cite{RiShan1942}. Therefore, $\Sol_n(\mathbb{F}; \mathrm{OA}, \mathrm{OM})$ is the number of two-terminal series--parallel networks with $n$ unlabeled edges, and our recurrence relations extend the classical ones to all the other nontrivial pairs $(\alpha, \beta)$.

\subsection{The restriction AI}\label{sc_ai}

In this subsection, we complete the recurrence relations for the case $\alpha = \mathrm{AI}$. Let $\mathbb{F}$ be a field such that $\operatorname{char}(\mathbb{F}) \neq 2$, and let $\beta \in \{\mathrm{OM}, \mathrm{MD}, \mathrm{MI}\}$. Since the additive inverse of an $(\mathrm{AI}, \beta)$-expression is also an $(\mathrm{AI}, \beta)$-expression, each equivalence class of $\cong_{\pm}$ that contains an $(\mathrm{AI}, \beta)$-expression consists solely of $(\mathrm{AI}, \beta)$-expressions. Moreover, each equivalence class of $\cong_{\pm}$ that consists of neutral expressions is also an equivalence class of $\cong$, while each equivalence class of $\cong_{\pm}$ that consists of non-neutral expressions is the union of two distinct equivalence classes of $\cong$, each of which consists of the additive inverses of the expressions from the other. To keep track of this, we introduce the following auxiliary sequences.

\pagebreak
\begin{definition}
For any field $\mathbb{F}$ such that $\operatorname{char}(\mathbb{F}) \neq 2$, $\beta \in \{\mathrm{OM}, \mathrm{MD}, \mathrm{MI}\}$ and $k \in \mathbb{N}$, let:
\begin{enumerate}[label=\textbf{(\roman*)}]
\item $\widetilde{s}_k$ (resp.\ $\widetilde{p}_k$) be the number of equivalence classes of $\cong_{\pm}$ of weight $k$ that contain a sum-type (resp.\ product-type) $(\mathrm{AI}, \beta)$-expression;
\item $\overline{s}_k$ (resp.\ $\overline{p}_k$) be the number of equivalence classes of $\cong_{\pm}$ of weight $k$ that contain a neutral sum-type (resp.\ product-type) $(\mathrm{AI}, \beta)$-expression; and
\item $\hat{s}_k$ (resp.\ $\hat{p}_k$) be the number of equivalence classes of $\cong_{\pm}$ of weight $k$ that contain a non-neutral sum-type (resp.\ product-type) $(\mathrm{AI}, \beta)$-expression.
\end{enumerate}
\end{definition}

As before, we omit $\mathbb{F}$ and $\beta$ from this notation, and we denote the sequences $(\widetilde{s}_i)_{i \in \mathbb{N}}$ and $(\hat{s}_i)_{i \in \mathbb{N}}$ by $\widetilde{s}$ and $\hat{s}$, respectively. The following result links these auxiliary sequences with $s$ and $p$.

\begin{proposition}\label{relation_prop}
Let $\mathbb{F}$ be a field such that $\operatorname{char}(\mathbb{F}) \neq 2$, and let $\beta \in \{\mathrm{OM}, \mathrm{MD}, \mathrm{MI}\}$. Then for $\alpha = \mathrm{AI}$ and any $k \in \mathbb{N}$, we have
\[
    \widetilde{s}_k = \frac{s_k + \overline{s}_k}{2}, \quad \hat{s}_k = \frac{s_k - \overline{s}_k}{2}, \quad p_k = \widetilde{p}_k + \hat{p}_k \quad \mbox{and} \quad \overline{p}_k = \widetilde{p}_k - \hat{p}_k.
\]
\end{proposition}

\begin{proof}
Let $k \in \mathbb{N}$. Since each equivalence class of $\cong_{\pm}$ that consists of neutral (resp.\ non-neutral) expressions is the union of one (resp.\ two) equivalence classes of $\cong$, we have $s_k = \overline{s}_k + 2 \hat{s}_k$ and $p_k = \overline{p}_k + 2 \hat{p}_k$. Moreover, $\widetilde{s}_k = \overline{s}_k + \hat{s}_k$ and $\widetilde{p}_k = \overline{p}_k + \hat{p}_k$, which gives the result.
\end{proof}

\begin{proposition}\label{s_tilde_prop}
Let $\mathbb{F}$ be a field such that $\operatorname{char}(\mathbb{F}) \neq 2$, and let $\beta \in \{\mathrm{OM}, \mathrm{MD}, \mathrm{MI}\}$. Then for $\alpha = \mathrm{AI}$ and any $k \ge 2$, we have $\overline{s}_k = m_k(\eta) - \overline{p}_k$, where $\eta = (\eta_i)_{i \in \mathbb{N}}$ is the sequence given by $\eta_i = \overline{p}_i + [\![i \mbox{ is even}]\!] \, \hat{p}_{\frac{i}{2}}$.
\end{proposition}

\begin{proof}
For every $i \in \mathbb{N}$, we regard as the colors for the part $i$ the $\overline{p}_i$ equivalence classes of $\cong_{\pm}$ of weight $i$ that contain a neutral product-type $(\mathrm{AI}, \beta)$-expression and, if $i$ is even, the $\hat{p}_{\frac{i}{2}}$ equivalence classes of $\cong_{\pm}$ of weight $\frac{i}{2}$ that contain a non-neutral product-type $(\mathrm{AI}, \beta)$-expression. Thus, there are exactly $\eta_i$ colors for the part $i$. A color of the first kind represents one neutral product-type expression, while a color of the second kind represents a pair of non-neutral product-type expressions $h$ and $-h$.

By Proposition \ref{sum_rel_prop}, the equivalence class of $\cong$ of a sum-type $(\mathrm{AI}, \beta)$-expression $\sum_{i=1}^r f_i$, where $r \ge 2$ and $f_1, f_2, \ldots, f_r$ are product-type $(\mathrm{AI}, \beta)$-expressions with mutually disjoint sets of contained variables, is determined by the multiset of the equivalence classes of $\cong$ of $f_1, f_2, \ldots, f_r$. By Theorem~\ref{sum_neutral_th}, the equivalence class of $\sum_{i=1}^r f_i$ consists of neutral expressions if and only if the summands $f_1, f_2, \ldots, f_r$ can be grouped into single neutral summands and pairs of non-neutral summands of the form $h$ and $-h$, up to relabeling. Therefore, the equivalence classes of $\cong$ of weight $k$ that contain a neutral sum-type $(\mathrm{AI}, \beta)$-expression correspond bijectively to the colored partitions counted by $m_k(\eta)$ that represent at least two summands. The only colored partitions counted by $m_k(\eta)$ that represent a single summand are the $\overline{p}_k$ colored partitions with one part whose color is of the first kind, hence $\overline{s}_k = m_k(\eta) - \overline{p}_k$.
\end{proof}

\noindent
The next proposition can be proved analogously to Proposition \ref{oa_prop}, so we omit the proof.

\begin{proposition}\label{q_prop}
Let $\mathbb{F}$ be a field such that $\operatorname{char}(\mathbb{F}) \neq 2$, and let $\beta \in \{\mathrm{OM}, \mathrm{MD}, \mathrm{MI}\}$. Then for $\alpha = \mathrm{AI}$ and any $k \ge 2$, we have
\begin{equation}\label{q_eq}
    \widetilde{p}_k = \begin{cases}
        \overline{m}_k(\widetilde{s}), & \mbox{if } \beta = \mathrm{OM},\\
        \overline{m}_k(\widetilde{s}) + \sum_{i=1}^{k-1} m_i(\widetilde{s}) \, m_{k-i}(\widetilde{s}), & \mbox{if } \beta = \mathrm{MD},\\
        \widetilde{s}_k + \overline{m}_k(2\widetilde{s}), & \mbox{if } \beta = \mathrm{MI}.
    \end{cases}
\end{equation}
\end{proposition}

By Theorem \ref{product_neutral_th}, a product-type expression is non-neutral if and only if all of its factors are non-neutral, so the following proposition can also be proved in the same manner.

\begin{proposition}\label{r_prop}
Let $\mathbb{F}$ be a field such that $\operatorname{char}(\mathbb{F}) \neq 2$, and let $\beta \in \{\mathrm{OM}, \mathrm{MD}, \mathrm{MI}\}$. Then for $\alpha = \mathrm{AI}$ and any $k \ge 2$, we have
\begin{equation}\label{r_eq}
    \hat{p}_k = \begin{cases}
        \overline{m}_k(\hat{s}), & \mbox{if } \beta = \mathrm{OM},\\
        \overline{m}_k(\hat{s}) + \sum_{i=1}^{k-1} m_i(\hat{s}) \, m_{k-i}(\hat{s}), & \mbox{if } \beta = \mathrm{MD},\\
        \hat{s}_k + \overline{m}_k(2\hat{s}), & \mbox{if } \beta = \mathrm{MI}.
    \end{cases}
\end{equation}
\end{proposition}

For $\alpha = \mathrm{AI}$, the initial values are
\begin{align*}
    s_1 &= 2, & \widetilde{s}_1 &= 1, & \overline{s}_1 &= 0, & \hat{s}_1 &= 1,\\
    p_1 &= 2 (1 + [\![\beta = \mathrm{MI}]\!]), & \widetilde{p}_1 &= 1 + [\![\beta = \mathrm{MI}]\!], & \overline{p}_1 &= 0, & \hat{p}_1 &= 1 + [\![\beta = \mathrm{MI}]\!].
\end{align*}
Indeed, each $(\mathrm{AI}, \beta)$-expression with exactly one contained variable is of the form $x$ or $-x$ or, if $\beta = \mathrm{MI}$, of the form $\frac{1}{x}$ or $-\frac{1}{x}$, for some $x \in X$, and none of these expressions is neutral. In particular, $\Sol_1(\mathbb{F}; \mathrm{AI}, \beta) = p_1$. Propositions \ref{s_prop} and \ref{relation_prop}--\ref{r_prop}, together with the initial values listed above, can now be used to compute $\Sol_n(\mathbb{F}; \mathrm{AI}, \beta)$ for every $n \in \mathbb{N}$. Since neither these recurrence relations nor the initial values depend on $\mathbb{F}$, the numbers $\Sol_n(\mathbb{F}; \mathrm{AI}, \beta)$ are the same for all the fields $\mathbb{F}$ such that $\operatorname{char}(\mathbb{F}) \neq 2$.

\section{Algorithm overview}\label{sc_algorithm}

In this section, we use the recurrence relations from Section \ref{sc_recurrences} to derive an algorithm that, given $\alpha \in \{\mathrm{OA}, \mathrm{AS}, \mathrm{AI}\}$, $\beta \in \{\mathrm{OM}, \mathrm{MD}, \mathrm{MI}\}$ and $n \in \mathbb{N}$, computes $\Sol_k(\mathbb{F}; \alpha, \beta)$ for every $k \in \{1, 2, \ldots, n\}$, where $\mathbb{F}$ is any field such that $\operatorname{char}(\mathbb{F}) \neq 2$ if $\alpha \in \{\mathrm{AS}, \mathrm{AI}\}$. A \texttt{C++} implementation of this algorithm is available in \cite{GitLab}. The algorithm requires an efficient computation of the numbers of colored partitions that appear in Propositions \ref{s_prop}, \ref{oa_prop} and \ref{s_tilde_prop}--\ref{r_prop}.

For any sequence $w = (w_i)_{i \in \mathbb{N}}$ of nonnegative integers, the sequence $(m_k(w))_{k \in \mathbb{N}_0}$ is known as the Euler transform of $w$; see \cite{BerSlo1995}. It can be efficiently computed by using a classical recurrence relation that involves the numbers
\[
    c_i(w) \coloneqq \sum_{j \in \mathbb{N}, \, j \mid i} j \, w_j,
\]
defined for any $i \in \mathbb{N}$. For the sake of completeness, we include a short combinatorial proof of this recurrence relation.

\begin{lemma}\label{euler_lemma}
Let $w = (w_i)_{i \in \mathbb{N}}$ be a sequence of nonnegative integers. Then for any $k \in \mathbb{N}$, we have
\[
    k \, m_k(w) = \sum_{i=1}^k c_i(w) \, m_{k-i}(w).
\]
\end{lemma}

\begin{proof}
Let $\mathcal{P}$ be the set of the colored partitions of $k$ counted by $m_k(w)$. For any $P \in \mathcal{P}$, $j \in \mathbb{N}$ and $i \in \{1, 2, \ldots, w_j\}$, let $P(j, i)$ denote the number of parts $j$ of color $i$ in $P$. Since the parts of each $P \in \mathcal{P}$ sum up to $k$, we get
\[
    k \, m_k(w) = \sum_{P \in \mathcal{P}} \sum_{j=1}^k \sum_{i=1}^{w_j} j \, P(j, i) = \sum_{j=1}^k j \sum_{i=1}^{w_j} \sum_{P \in \mathcal{P}} P(j, i).
\]
Now, let $j \in \{1, 2, \ldots, k\}$ and $i \in \{1, 2, \ldots, w_j\}$. For any $r \in \{1, 2, \ldots, \lfloor \frac{k}{j} \rfloor\}$, removing $r$ parts $j$ of color $i$ gives a bijection between the partitions $P \in \mathcal{P}$ such that $P(j, i) \ge r$ and the colored partitions of $k - rj$ counted by $m_{k - rj}(w)$. Therefore,
\[
    \sum_{P \in \mathcal{P}} P(j, i) = \sum_{r=1}^{\lfloor \frac{k}{j} \rfloor} \left| \{ P \in \mathcal{P} : P(j, i) \ge r \} \right| = \sum_{r=1}^{\lfloor \frac{k}{j} \rfloor} m_{k - rj}(w),
\]
which gives
\[
    k \, m_k(w) = \sum_{j=1}^k \sum_{r=1}^{\lfloor \frac{k}{j} \rfloor} j \, w_j \, m_{k - rj}(w).
\]
By grouping the terms according to $i = rj$, we obtain
\[
    k \, m_k(w) = \sum_{i=1}^k \Bigg( \sum_{j \in \mathbb{N}, \, j \mid i} j \, w_j \Bigg) m_{k-i}(w) = \sum_{i=1}^k c_i(w) \, m_{k-i}(w). \qedhere
\]
\end{proof}

The recurrence relations from Section \ref{sc_recurrences} involve the numbers of colored partitions for several sequences $w$, namely $p$, $s$, $2s$, $\eta$, $\widetilde{s}$, $2\widetilde{s}$, $\hat{s}$ and $2\hat{s}$. These sequences are not known in advance, since they are computed by the same recurrence relations, one index at a time. In particular, for each $k \ge 2$, the number $\overline{m}_k(w)$ is needed before $w_k$ is known. For example, if $\alpha = \mathrm{AI}$, then $\overline{m}_k(p)$ is needed to compute $s_k$, which is needed to compute $\widetilde{s}_k$ and therefore $p_k$. Thus, Lemma \ref{euler_lemma} cannot be applied directly, since the computation of $m_k(w)$ requires $w_k$. However, $\overline{m}_k(w)$ depends only on $w_1, w_2, \ldots, w_{k-1}$, so the required numbers can be computed by using the following data structure, which we describe for an arbitrary sequence of nonnegative integers.

For any given $n \in \mathbb{N}$, the data structure processes a sequence $w = (w_i)_{i=1}^n$ of nonnegative integers in $n$ stages. For each $k \in \{1, 2, \ldots, n\}$, at the beginning of stage $k$, the elements $w_1, w_2, \ldots, w_{k-1}$ are known, while $w_k, w_{k+1}, \ldots, w_n$ are not, and the data structure performs the following two operations in the given order:
\begin{enumerate}[label=\textbf{(\roman*)}]
\item\label{op1} the computation of $\overline{m}_k(w)$; and
\item\label{op2} the addition of $w_k$ colors for the part $k$, once $w_k$ becomes known, after which $m_k(w) = \overline{m}_k(w) + w_k$ is also known.
\end{enumerate}

The data structure stores two arrays $(\gamma_i)_{i=1}^n$ and $(\nu_i)_{i=0}^n$, where initially $\nu_0 = 1$, while $\gamma_i = 0$ for every $i \in \{1, 2, \ldots, n\}$. In stage $k$, operation \ref{op1} is performed by setting
\begin{equation}\label{compute_eq}
    \nu_k \gets \frac{1}{k} \sum_{i=1}^k \gamma_i \nu_{k-i},
\end{equation}
while operation \ref{op2} is performed by adding $k w_k$ to $\gamma_i$ for every $i \in \{k, 2k, \ldots, \lfloor \frac{n}{k} \rfloor k\}$ and adding $w_k$ to $\nu_k$. By induction on $k$, at the beginning of stage $k$, we have $\gamma_i = \sum_{j \in \{1, 2, \ldots, k-1\}, \, j \mid i} j \, w_j$ for every $i \in \{1, 2, \ldots, n\}$ and $\nu_i = m_i(w)$ for every $i \in \{0, 1, \ldots, k-1\}$. Thus, Lemma \ref{euler_lemma} applied to the sequence obtained from $w$ by replacing $w_k, w_{k+1}, \ldots, w_n$ with zeros shows that operation \ref{op1} sets $\nu_k$ to $\overline{m}_k(w)$, while after operation \ref{op2}, we have $\nu_k = m_k(w)$.

For $\alpha = \mathrm{OA}$, the algorithm is based on Propositions \ref{s_prop} and \ref{oa_prop}. If $\beta \in \{\mathrm{OM}, \mathrm{MD}\}$, then (\ref{oa_eq}) involves the numbers of colored partitions for the sequence $s$, while if $\beta = \mathrm{MI}$, then it involves those for the sequence $2s$. Thus, the algorithm uses a data structure $D^{(p)}$ for the sequence $p$, together with a data structure $D^{(s)}$ for the sequence $s$ if $\beta \in \{\mathrm{OM}, \mathrm{MD}\}$, or a data structure $D^{(2s)}$ for the sequence $2s$ if $\beta = \mathrm{MI}$. For any $\omega \in \{p, s, 2s\}$, we denote the array $(\nu_i)_{i=0}^n$ of $D^{(\omega)}$ by $(\nu^{(\omega)}_i)_{i=0}^n$. For each $k \in \{1, 2, \ldots, n\}$ in increasing order, the algorithm performs the following steps.
\begin{enumerate}[label=\textbf{(\arabic*)}]
\item\label{soa1} Compute $\nu_k$ in both data structures via (\ref{compute_eq}).
\item\label{soa2} If $k = 1$, set $s_1$, $p_1$ and $\Sol_1(\mathbb{F}; \mathrm{OA}, \beta)$ to their initial values. Otherwise, set $s_k \gets \nu^{(p)}_k$ and compute $p_k$ via (\ref{oa_eq}), by using $\nu^{(s)}_k$ in place of $\overline{m}_k(s)$ and $\nu^{(s)}_i$ in place of $m_i(s)$ for every $i \in \{1, 2, \ldots, k-1\}$ if $\beta \in \{\mathrm{OM}, \mathrm{MD}\}$, or $\nu^{(2s)}_k$ in place of $\overline{m}_k(2s)$ if $\beta = \mathrm{MI}$. Then set $\Sol_k(\mathbb{F}; \mathrm{OA}, \beta) \gets s_k + p_k$.
\item\label{soa3} Add $p_k$ colors for the part $k$ to $D^{(p)}$. Moreover, add $s_k$ colors for the part $k$ to $D^{(s)}$ if $\beta \in \{\mathrm{OM}, \mathrm{MD}\}$, or $2 s_k$ colors for the part $k$ to $D^{(2s)}$ if $\beta = \mathrm{MI}$.
\end{enumerate}
In each data structure, steps \ref{soa1} and \ref{soa3} perform operations \ref{op1} and \ref{op2} of stage $k$, respectively. Therefore, at the moment when they are used in step \ref{soa2}, we have $\nu^{(p)}_k = \overline{m}_k(p)$, as well as $\nu^{(s)}_k = \overline{m}_k(s)$ and $\nu^{(s)}_i = m_i(s)$ for every $i \in \{1, 2, \ldots, k-1\}$ if $\beta \in \{\mathrm{OM}, \mathrm{MD}\}$, or $\nu^{(2s)}_k = \overline{m}_k(2s)$ if $\beta = \mathrm{MI}$. Thus, the algorithm correctly computes all the values.

For $\alpha = \mathrm{AI}$, the algorithm is based on Propositions \ref{s_prop} and \ref{relation_prop}--\ref{r_prop}. Similarly to the case $\alpha = \mathrm{OA}$, it uses data structures $D^{(p)}$ and $D^{(\eta)}$ for the sequences $p$ and $\eta$, together with data structures $D^{(\widetilde{s})}$ and $D^{(\hat{s})}$ for the sequences $\widetilde{s}$ and $\hat{s}$ if $\beta \in \{\mathrm{OM}, \mathrm{MD}\}$, or data structures $D^{(2\widetilde{s})}$ and $D^{(2\hat{s})}$ for the sequences $2\widetilde{s}$ and $2\hat{s}$ if $\beta = \mathrm{MI}$. For any $\omega \in \{p, \eta, \widetilde{s}, \hat{s}, 2\widetilde{s}, 2\hat{s}\}$, we denote the array $(\nu_i)_{i=0}^n$ of $D^{(\omega)}$ by $(\nu^{(\omega)}_i)_{i=0}^n$. For each $k \in \{1, 2, \ldots, n\}$ in increasing order, the algorithm performs the following steps.
\begin{enumerate}[label=\textbf{(\arabic*)}]
\item\label{sai1} Compute $\nu_k$ in each of the four data structures via (\ref{compute_eq}).
\item\label{sai2} If $k = 1$, set $s_1$, $\widetilde{s}_1$, $\overline{s}_1$, $\hat{s}_1$, $p_1$, $\widetilde{p}_1$, $\overline{p}_1$, $\hat{p}_1$ and $\Sol_1(\mathbb{F}; \mathrm{AI}, \beta)$ to their initial values. Otherwise, set $s_k \gets \nu^{(p)}_k$ and $\overline{s}_k \gets \nu^{(\eta)}_k + [\![k \mbox{ is even}]\!] \, \hat{p}_{\frac{k}{2}}$, and compute $\widetilde{s}_k$ and $\hat{s}_k$ via Proposition \ref{relation_prop}. Then compute $\widetilde{p}_k$ via (\ref{q_eq}), by using $\nu^{(\widetilde{s})}_k$ in place of $\overline{m}_k(\widetilde{s})$ and $\nu^{(\widetilde{s})}_i$ in place of $m_i(\widetilde{s})$ for every $i \in \{1, 2, \ldots, k-1\}$ if $\beta \in \{\mathrm{OM}, \mathrm{MD}\}$, or $\nu^{(2\widetilde{s})}_k$ in place of $\overline{m}_k(2\widetilde{s})$ if $\beta = \mathrm{MI}$, and compute $\hat{p}_k$ via (\ref{r_eq}) analogously, by using $D^{(\hat{s})}$ or $D^{(2\hat{s})}$. Finally, compute $p_k$ and $\overline{p}_k$ via Proposition \ref{relation_prop}, and set $\Sol_k(\mathbb{F}; \mathrm{AI}, \beta) \gets s_k + p_k$.
\item\label{sai3} Add $p_k$ colors for the part $k$ to $D^{(p)}$ and $\eta_k$ colors for the part $k$ to $D^{(\eta)}$. Moreover, add $\widetilde{s}_k$ and $\hat{s}_k$ colors for the part $k$ to $D^{(\widetilde{s})}$ and $D^{(\hat{s})}$, respectively, if $\beta \in \{\mathrm{OM}, \mathrm{MD}\}$, or $2 \widetilde{s}_k$ and $2 \hat{s}_k$ colors for the part $k$ to $D^{(2\widetilde{s})}$ and $D^{(2\hat{s})}$, respectively, if $\beta = \mathrm{MI}$.
\end{enumerate}
As before, in each data structure, steps \ref{sai1} and \ref{sai3} perform operations \ref{op1} and \ref{op2} of stage $k$, respectively. In particular, at the moment when they are used in step \ref{sai2}, we have $\nu^{(p)}_k = \overline{m}_k(p)$ and $\nu^{(\eta)}_k = \overline{m}_k(\eta) = m_k(\eta) - \eta_k$, hence $\nu^{(\eta)}_k + [\![k \mbox{ is even}]\!] \, \hat{p}_{\frac{k}{2}} = m_k(\eta) - \overline{p}_k$. Therefore, Propositions \ref{s_prop} and \ref{s_tilde_prop} show that $s_k$ and $\overline{s}_k$ are computed correctly. Moreover, the same argument as for $\alpha = \mathrm{OA}$ shows that $\widetilde{p}_k$ and $\hat{p}_k$ are computed correctly by Propositions \ref{q_prop} and \ref{r_prop}, respectively. Thus, the algorithm correctly computes all the values.

Finally, for $\alpha = \mathrm{AS}$, the algorithm relies on Proposition \ref{oa_as_ai_prop}, which gives
\[
    \Sol_k(\mathbb{F}; \mathrm{AS}, \beta) = \Sol_k(\mathbb{F}; \mathrm{AI}, \beta) - \Sol_k(\mathbb{F}; \mathrm{OA}, \beta)
\]
for every $k \in \{1, 2, \ldots, n\}$, since $\operatorname{char}(\mathbb{F}) \neq 2$. Thus, it performs the computations for both $\alpha = \mathrm{AI}$ and $\alpha = \mathrm{OA}$, and then subtracts the obtained values.

In step $k$, for both $\alpha = \mathrm{OA}$ and $\alpha = \mathrm{AI}$, operation \ref{op1} via (\ref{compute_eq}) requires $\Theta(k)$ arithmetic operations in each data structure, as does the sum from (\ref{oa_eq}), (\ref{q_eq}) or (\ref{r_eq}) when $\beta = \mathrm{MD}$, while operation \ref{op2} requires $\mathcal{O}(\frac{n}{k})$ operations in each data structure. All the other computations in step $k$ require $\mathcal{O}(1)$ operations. Since the algorithm uses at most four data structures, while the case $\alpha = \mathrm{AS}$ amounts to performing the computations for both $\alpha = \mathrm{OA}$ and $\alpha = \mathrm{AI}$, it follows from
\[
    \sum_{k=1}^n k = \Theta(n^2) \quad \mbox{and} \quad \sum_{k=1}^n \frac{n}{k} = \Theta(n \log n)
\]
that the algorithm uses $\Theta(n^2)$ arithmetic operations on arbitrary precision integers, for any $\alpha \in \{\mathrm{OA}, \mathrm{AS}, \mathrm{AI}\}$. Besides, it uses $\Theta(n)$ memory, measured in the number of stored arbitrary precision integers.

\section{Conclusion}\label{sc_conclusion}

The goal of this paper was to count the $\mathbb{F}$-arithmetic expressions in $n$ distinct variables up to relabeling, for any field $\mathbb{F}$ and all 16 combinations $(\alpha, \beta)$ of considered restrictions on the allowed operations. To this end, we relied on the theory developed in \cite{StoRanDam2026} for counting the $\mathbb{F}$-arithmetic expressions in $n$ given distinct variables. We proved Proposition \ref{oa_as_ai_prop}, which reduced the counting problem for the nine nontrivial pairs $(\alpha, \beta)$ to six of them. Afterwards, we developed Propositions \ref{type_rel_prop}--\ref{product_rel_prop}, which describe the structural decomposition properties of sum-type and product-type expressions up to relabeling, and Theorems \ref{sum_neutral_th} and \ref{product_neutral_th}, which characterize the $\mathbb{F}$-arithmetic expressions equivalent to their own additive inverse. These results allowed us to derive recurrence relations that are used by an algorithm based on dynamic programming and the Euler transform.

Although the structural decomposition results are theoretically similar to those from \cite{StoRanDam2026}, the recurrence relations and, especially, the algorithm are fundamentally different in nature. Namely, equivalence up to relabeling leads to counting colored partitions of integers instead of partitions of sets of variables, which requires different recurrence relations and a different computational approach.

In addition, we have executed the \texttt{C++} implementation of the algorithm for $n = 1000$ and all nine nontrivial pairs $(\alpha, \beta)$. The obtained values are available in the folder \texttt{results} of the repository \cite{GitLab}, with the values for $n \le 10$ also given in Table \ref{tab_values}. For $(\alpha, \beta) = (\mathrm{AS}, \mathrm{MD})$, our values for $n \le 17$ coincide with those obtained by Cohen \cite{Cohen2026} for arithmetic expressions over the projectively extended real line. Moreover, for $(\alpha, \beta) = (\mathrm{OA}, \mathrm{OM})$, our recurrence relations coincide with the classical ones for two-terminal series--parallel networks with unlabeled edges \cite{RiShan1942}, so our results extend these recurrence relations to all the other nontrivial pairs $(\alpha, \beta)$. Together with \cite{StoRanDam2026}, this completes the enumeration of arithmetic expressions in distinct variables under all the considered restrictions, both when the variables are distinguishable and when the expressions are counted up to relabeling.

\begin{table}[t]
\centering
\small
\renewcommand{\arraystretch}{1.3}
\setlength{\tabcolsep}{4pt}
\begin{tabular}{|c||r|r|r|r|r|r|r|r|r|}
\hline
\multirow{2}{*}[-1.5pt]{$n$} & \multicolumn{3}{c|}{OA} & \multicolumn{3}{c|}{AS} & \multicolumn{3}{c|}{AI} \\
\cline{2-10}
& \multicolumn{1}{c|}{OM} & \multicolumn{1}{c|}{MD} & \multicolumn{1}{c|}{MI} & \multicolumn{1}{c|}{OM} & \multicolumn{1}{c|}{MD} & \multicolumn{1}{c|}{MI} & \multicolumn{1}{c|}{OM} & \multicolumn{1}{c|}{MD} & \multicolumn{1}{c|}{MI} \\
\hline
\hline
1 & 1 & 1 & 2 & 1 & 1 & 2 & 2 & 2 & 4 \\
\hline
2 & 2 & 3 & 9 & 3 & 4 & 17 & 5 & 7 & 26 \\
\hline
3 & 4 & 9 & 48 & 9 & 18 & 168 & 13 & 27 & 216 \\
\hline
4 & 10 & 32 & 324 & 31 & 93 & 1914 & 41 & 125 & 2238 \\
\hline
5 & 24 & 121 & 2376 & 108 & 500 & 23300 & 132 & 621 & 25676 \\
\hline
6 & 66 & 497 & 18924 & 404 & 2844 & 298606 & 470 & 3341 & 317530 \\
\hline
7 & 180 & 2122 & 157680 & 1535 & 16621 & 3958496 & 1715 & 18743 & 4116176 \\
\hline
8 & 522 & 9418 & 1362258 & 6022 & 99674 & 53882616 & 6544 & 109092 & 55244874 \\
\hline
9 & 1532 & 42857 & 12077772 & 23990 & 608448 & 748781408 & 25522 & 651305 & 760859180 \\
\hline
10 & 4624 & 199265 & 109301094 & 97227 & 3770744 & 10583293152 & 101851 & 3970009 & 10692594246 \\
\hline
\end{tabular}
\caption{The values $\Sol_n(\mathbb{F}; \alpha, \beta)$ for $n \le 10$ and the nine nontrivial pairs $(\alpha, \beta)$, where $\mathbb{F}$ is any field such that $\operatorname{char}(\mathbb{F}) \neq 2$ if $\alpha \in \{\mathrm{AS}, \mathrm{AI}\}$. If $\operatorname{char}(\mathbb{F}) = 2$, then the values for $\alpha \in \{\mathrm{AS}, \mathrm{AI}\}$ coincide with the corresponding values for $\alpha = \mathrm{OA}$.}
\label{tab_values}
\end{table}

\section*{Declarations}

\noindent\textbf{Generative AI and AI-assisted technologies.}
The authors used Claude (Anthropic) to assist with the derivation of the algorithm and with drafting and editing the text of this paper. All the mathematical arguments and algorithmic results presented in this paper were critically reviewed and verified by the authors, who take full responsibility for the content of this paper.

\medskip
\noindent\textbf{Funding.}
I.~Damnjanović was supported by the Ministry of Science, Technological Development and Innovation of the Republic of Serbia, grant number 451-03-34/2026-03/200102, and the Science Fund of the Republic of Serbia, grant \#6767, Lazy walk counts and spectral radius of threshold graphs --- LZWK.

\medskip
\noindent\textbf{Conflict of interest.}
The authors declare that they have no conflict of interest.

\medskip
\noindent\textbf{Data and code availability.}
The \texttt{C++} implementation of the derived algorithm, together with the obtained computational results, is available in \cite{GitLab}.


\begin{thebibliography}{99}
\bibitem{Cohen2026}
B.\ Cohen,
The number of non-isomorphic arithmetic expressions that can be constructed using $+$, $-$, $\times$ and $\div$,
\arxiv{2602.18522}{math.CO}.
\end{thebibliography}
\end{document}